\documentclass[reprint,aps,pre,superscriptaddress,showkeys,nofootinbib,floatfix]{revtex4-2}

\usepackage[utf8]{inputenc}
\usepackage[T1]{fontenc}
\usepackage{textcomp}
\usepackage{microtype}
\usepackage{gensymb}
\usepackage{graphicx}
\usepackage{amsmath,amssymb}
\usepackage{bm}
\usepackage[dvipsnames]{xcolor}
\usepackage[normalem]{ulem}
\usepackage[colorlinks=true,linkcolor=blue,citecolor=blue,urlcolor=blue]{hyperref}

\begin{document}

\title{Interfacial Anchoring and Tilting Control Topological Defect Structures in Nematic Microwells}

\author{Taha Andac}
\thanks{These authors contributed equally to this work.}
\affiliation{Physics Department, Koç University, Rumelifeneri Yolu, 34450 Sarıyer, Istanbul, Türkiye}

\author{Aslı Karausta}
\thanks{These authors contributed equally to this work.}
\affiliation{Department of Chemical Engineering, Middle East Technical University, Dumlupınar Bulvarı No.1, 06800 Çankaya, Ankara, Türkiye}

\author{Emre Bukusoglu}
\email{emrebuk@metu.edu.tr}
\affiliation{Department of Chemical Engineering, Middle East Technical University, Dumlupınar Bulvarı No.1, 06800 Çankaya, Ankara, Türkiye}
\affiliation{Department of Micro and Nanotechnology, Middle East Technical University, Dumlupınar Bulvarı No.1, 06800 Çankaya, Ankara, Türkiye}

\author{Livio N. Carenza}
\email{lcarenza@ku.edu.tr}
\affiliation{Physics Department, Koç University, Rumelifeneri Yolu, 34450 Sarıyer, Istanbul, Türkiye}

\date{\today}

\begin{abstract}
Nematic liquid crystals confined in microscopic wells with fluidic interfaces offer a route to programmable materials with unique optical textures depending on the resulting director configurations, yet how competing interfacial anchoring conditions couple with sharp-edged geometric confinement remains poorly understood. Here we combine polarized optical microscopy and lattice Boltzmann simulations to study 5CB confined in rectangular epoxy microwells that present a tangential (water) or a homeotropic (air) anchoring condition at their open face, against walls whose easy axis is tilted from the normal. Under tangential anchoring, the director relaxes into a smooth defect-free configuration or, when defective, nucleates a single interfacial point defect (boojum). Under homeotropic anchoring, by contrast, the mismatch between the wall and top boundary conditions is instead accommodated by disclination lines pinned to the microwell edges. We show that the fate of these lines is set by the local splay or bend character of the director along the two edges they span. This mechanism explains the coexistence of stable and transient defective states observed experimentally, and links the microscopic dynamics of individual disclinations to the macroscopic optical textures of the confined LC. By showing how the interplay between wall tilt and interfacial anchoring can be leveraged to select, stabilize, or erase specific topological defects, this work provides design principles for LC-based micro-optical elements, reconfigurable topological substrates, and interfacially responsive microfluidic sensors.
\end{abstract}


\maketitle

\section{Introduction}

The anisotropic fluidic nature of liquid crystals (LCs) presents a paradigm in soft matter physics that promises  technological applications in optics, sensors, and LC-based micro-robots as well as providing contexts ubiquitous in biological systems~\cite{lagerwall2012new,humar2010microlasers,carlton2013chemical,pilzdacunha2020bioinspired,doostmohammadi2018active,armengol2023epithelial}. Due to their elasticity and topological features, the most promising functional properties arise when the LCs are confined into microscopic geometries~\cite{kleman1989defects,alexander2012colloquium,smalyukh2020review,carenza2022cholesteric}. In such systems, the ordering of LCs is significantly influenced by the competition between their elastic relaxation in the bulk and ordering symmetry at the contacting interfaces, which possess remarkable sensitivity to the chemical structures which ultimately define the boundary properties~\cite{jerome1991surface,lockwood2008self}.
The control of topology under geometric confinement resonates well beyond soft matter physics, offering insight into phenomena as diverse as active biological tissue dynamics~\cite{saw2017topological,doostmohammadi2018active,turiv2020topology,armengol2023epithelial}, tunable micro-photonic elements~\cite{humar2010microlasers,sasaki2016large}, elasticity-driven particle assembly in microfluidics~\cite{musevic2006two,nych2013assembly,luo2018tunable}, and even laboratory analogues of cosmological symmetry-breaking~\cite{chuang1991cosmology}. Understanding how LC structures form and transition between one another is therefore of interest not only within soft matter but across physics, biology, and engineering more broadly. Within this landscape, controlling LC configurations in microscopically confined geometries is itself a fertile platform for probing fundamental topological phenomena~\cite{head2024majorana}, while also enabling advanced applications in tunable optics, biochemical sensors, microfluidic devices, and reconfigurable functional soft materials~\cite{carlton2013chemical,sengupta2015topological,wang2016topological}.

\begin{figure*}[t!]
\centering
\includegraphics[width=.98\linewidth]{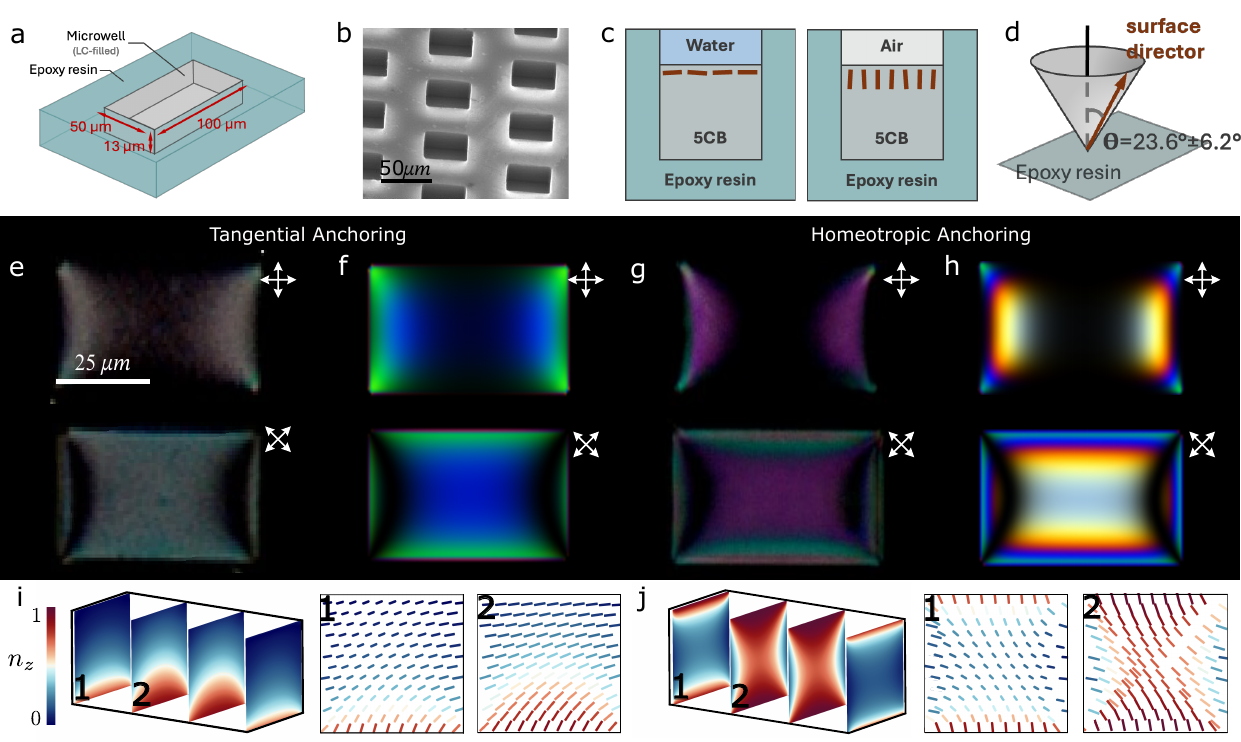}
\caption{\textbf{Microwell geometry, boundary conditions, and representative results.} (a) Schematic of the microwell system. (b) Scanning Electron Microscope (SEM) image of rectangular shaped epoxy microwells. (c) Schematic of LC anchoring at the upper interface: the LC–water interface induces homeotropic anchoring, whereas the LC–air interface induces tangential anchoring. (d) Schematic of LC–epoxy anchoring, for which the director can orient within a cone characterized by $\theta_0=23.6\degree \pm 6.2\degree$. Polarized optical microscopy (POM) textures for tangential anchoring: (e) experimental and (f) simulated; and for homeotropic anchoring: (g) experimental and (h) simulated. (i, j) Simulated director configurations in microwell systems under (i) tangential and (j) homeotropic anchoring. The color scale shows $n_z$, the $z$-component of the director. The numbered sections $1$ and $2$ indicate the cross-sectional planes for which the corresponding director fields are shown in the adjacent planes.}
\label{fig:fig1}
\end{figure*}

Although director configurations of LCs in symmetric or continuous geometries, such as spherical droplets~\cite{fernandeznieves2007novel,lopezleon2011frustrated,koizumi2023topological,carenza2019rotation}, cylindrical capillaries~\cite{jeong2015chiral}, rectangular channels~\cite{copar2020microfluidic,ozen2026nematic}, and planar cells~\cite{jerome1991surface,kralj2014order}, have been extensively investigated, studies of the LC structures that result upon confining LCs in geometries allowing for contact with a fluidic phase (aqueous phases or gas) have several unique characteristics that differentiate them from solid interfaces. The fluidic interfaces of LCs are soft and easily deformed, and molecular species at the fluidic LC interfaces exhibit significantly higher mobility compared to those adsorbed on solid surfaces~\cite{lockwood2005self,lockwood2008self}. This enhanced interfacial mobility allows for interfacial reorganization of molecules in response to elastic stresses within the LC films, therefore resulting in  tunable anchoring at the contacting interfaces~\cite{brake2003biomolecular,morenorazo2012liquid,kim2018self}. Thus, using LCs to create a free interface with a fluidic medium makes them valuable in the context of responsive technological applications at the microscale and understanding the concepts of elasticity at deformable interfaces~\cite{carlton2013chemical,dedeoglu2026soft,ilhan2025shear,ozsahin2024responsive}. In addition, the LC structures achieved in sharp-edged, anisotropic micro-cavities remain poorly understood when compared to the smooth interfaced counterparts~\cite{kralj2014order,shi2022nematic,pawale2023dynamic}. Among these, microwells present a distinctive topological landscape where broken spatial symmetries and localized boundary stresses strongly couple with interfacial anchoring conditions~\cite{ohzono2012zigzag,tran2016lassoing,luo2018tunable}. Variations in interfacial anchoring characteristics can induce competing conditions, driving the system into meta-stable or novel equilibrium states~\cite{mathe2021defects,kralj2014order}. Moreover, to the best of our knowledge, most of the systems investigated so far were confined by homogenous interfaces promoting either planar \emph{or} homeotropic anchoring~\cite{fernandeznieves2007novel,jeong2015chiral,shi2022nematic,carenza2022cholesteric}.

Here, we present a combined experimental and computational study investigating the director configurations of nematic LCs confined within microwells with controlled heterogenous anchoring conditions. Using polarized optical microscopy, we systematically mapped the stable and transient LC configurations under varied interfacial anchoring regimes. We complemented these experimental observations by numerical simulations, which elucidated the details of the LC structures and their underlying formation mechanisms. This approach allows us to reconstruct three-dimensional director topologies, and classify the symmetries of the resulting LC configurations. By demonstrating how heterogenous  boundary conditions at the interfaces can be leveraged to precisely manipulate topological defects and molecular alignment within microscopic cavities, this  work offers foundational guidelines for designing LC-based micro-optical elements, reconfigurable topological substrates, and high-sensitivity microfluidic biological assays.

\section{Results}

\paragraph*{System setup.} We fabricated water-insoluble, rectangular-shaped, \textit{d}=$13\ \mu\text{m}$-deep microwells with lateral dimensions of $25\ \mu\text{m}\ (\textit{w}) \times 50\ \mu\text{m}\ (\textit{l})$, patterned into an epoxy resin substrate (Fig.~\ref{fig:fig1}a,b). To improve the wetting of 5CB within the microwell and to set a well-defined anchoring condition at the epoxy walls, all surfaces were functionalized with DMOAP prior to filling. We focused on two specific case studies, distinguished by the medium in contact with the open top face of the microwell: a 5CB--water interface, which favors degenerate tangential (planar) anchoring, and a 5CB--air interface, which favors homeotropic anchoring (Fig.~\ref{fig:fig1}c left and right, respectively)~\cite{brake2003biomolecular,lockwood2005self,mathe2021defects}. Although DMOAP treatment is nominally expected to impose strong homeotropic anchoring at the epoxy walls~\cite{lockwood2008self,miller2013introduction}, conoscopic imaging of sandwich cells built from a flat epoxy film and a DMOAP-coated glass slide revealed that the true easy axis at the microwell walls is tilted away from the surface normal by $23.6\degree \pm 6.2\degree$ (Fig.~\ref{fig:fig1}d).

\paragraph*{Defect-free baseline configurations.} Microwells filled with 5CB were imaged under a polarized optical microscope (POM) for both interfacial conditions. Representative defect-free micrographs for the water and air cases are shown in Fig.~\ref{fig:fig1}e,f and g,h respectively. For the water interface, under degenerate tangential boundary conditions at the top surface, we observed a bright, birefringent color filling the center of the well, with dark brushes running close to the short or long edges depending on the orientation of the crossed polarizers (Fig.~\ref{fig:fig1}e). This pattern indicates that the director field is not uniform and is shaped by the competition between the tilted anchoring at the microwell walls and the tangential anchoring at the water interface; the birefringence color and the angle-dependent position of the dark brushes are signatures of the resulting director distortion needed to satisfy both boundary conditions simultaneously.

To interpret these textures quantitatively and reconstruct the underlying three-dimensional director field, we performed Lattice Boltzmann (LB) simulations of the nemato-hydrodynamics~\cite{denniston2001lattice,denniston2004lattice,carenza2019lattice} of a nematic LC confined in a three-dimensional well, using boundary conditions matched to the experimental geometry (see Sec.~\ref{sec:methods} for numerical details). The simulated POM textures reproduce the experimental patterns closely (compare Fig.~\ref{fig:fig1}e and f), which we take as validation of the simulated director configuration. The corresponding three-dimensional director field $\bm{n}$ is shown in Fig.~\ref{fig:fig1}i, color-coded by its vertical component $n_z$. The prescribed tilted anchoring at the epoxy walls is well respected, with the director oriented at an angle $\theta_0$ with respect to the normal near the bottom and side walls and rotating continuously toward an in-plane orientation as it approaches the upper water interface, consistent with the imposed tangential boundary condition there. Cross-sections 1 and 2 in Fig.~\ref{fig:fig1}i illustrate this gradual reorientation, for two slices in proximity of the wall (1), and in the centre of the microwell (2).

\begin{figure*}[t!]
\centering
\includegraphics[width=.98\linewidth]{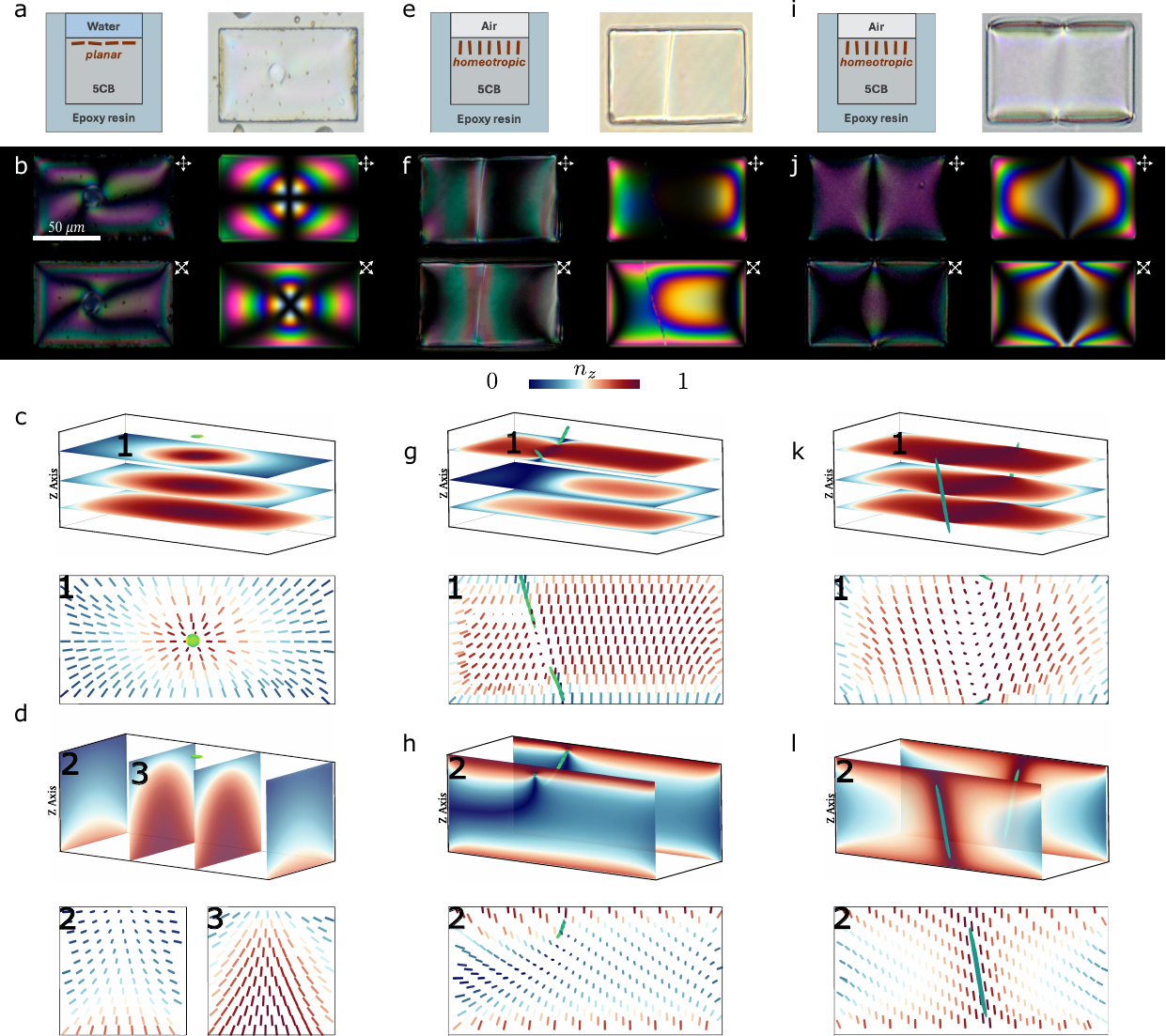}
\caption{\textbf{Defective configurations.} Each column corresponds to a defective configurations obtained with (a-d) LC-water, (e-h) and (i-l) LC-air interfaces. The first row (panels a, e, i) shows the anchoring conditions and the corresponding experimental bright-field images. The second row (panels b, f, j) shows the experimental POM images on the left and the corresponding numerical POM images on the right. Panels (c-l) show the director configurations for the corresponding states shown in the numerical POM images. Panels c, g, and k show the director projected onto the $xy$-plane, matching the viewing direction of the POM images. (c) Director configuration for the boojum defect, showing a hedgehog-like structure extending along the $z$-axis. (d) Director configuration of the boojum defect in the $yz$-plane. (g) Director configuration for a single disclination line in the $xy$-plane. (h) Director configuration for the single disclination line in the $xz$-plane. (k) Director configuration for two disclination lines extending along the microwell edges. (l) Director configuration for the two disclination lines in the $xz$-plane.}
\label{fig:fig2}
\end{figure*}

For the air interface, by contrast, the well centers appear dark under crossed polarizers (Fig.~\ref{fig:fig1}g,h), consistent with a director oriented along the microscope axis -- i.e., vertically -- through the bulk of the well.
Nonetheless, the dark brushes are not perfectly extinct and their position shifts with polarizer orientation, revealing a residual in-plane component of the director near the microwell walls. This is a direct consequence of the $23.6\degree$ tilted (rather than perfectly homeotropic) anchoring measured at the epoxy walls in Fig.~\ref{fig:fig1}d: even though the top air interface enforces a strongly homeotropic condition, the walls impose a small but non-negligible azimuthal tilted component that propagates into the bulk. The matching simulated texture (Fig.~\ref{fig:fig1}h) reproduces this effect.

The corresponding three-dimensional director map (Fig.~\ref{fig:fig1}j) shows a director that is close to vertical over most of the well volume -- consistent with the homeotropic top condition -- but that bends away from vertical as it approaches the side walls, tilting to match the $23.6\degree$ easy axis at the well boundary. Cross-sections 1 and 2 highlight this near-wall bend region, which is markedly more localized than the smooth reorientation seen in the tangential (water) case, reflecting the much stronger elastic penalty for maintaining near-homeotropic alignment against a wall anchoring condition that is only weakly tilted from the normal.

In the following text we will refer to the configurations described in Fig.~\ref{fig:fig1} as \emph{``baseline configurations''}.

\paragraph*{Defective configurations.}
Beyond the defect-free baseline configurations described above, a substantial fraction of the microwells relaxed instead into long-lived metastable states featuring topological defects, whose character depended qualitatively on the anchoring imposed at the top interface. We classify these defective configurations in Fig.~\ref{fig:fig2}.

Under tangential anchoring, the dominant defective configuration was a single point defect located at the center of the water interface, commonly referred to as a boojum (Fig.~\ref{fig:fig2}a,b). In bright-field and POM images, this state appears as a four-brush pattern converging onto a single point, with the brushes rotating rigidly upon rotation of the crossed polarizers -- the signature of a surface point defect with $+1$ topological charge~\cite{kleman1989defects,liu2013nematic}. This configuration was systematically observed also in simulations with analogous POM signatures (Fig.~\ref{fig:fig2}b). The corresponding simulated director field in Fig.~\ref{fig:fig2}c shows the in-plane director components radiating outward from the defect core in a hedgehog-like pattern, while Fig.~\ref{fig:fig2}d shows that, in the $yz$-plane, this hedgehog structure is rapidly escaping in the third dimension~\cite{alexander2012colloquium}, with the director achieving vertical alignment in the center of the microwell while leaving the director field close to the prescribed tilted anchoring at the side walls where it exhibits pronounced splay deformations. The boojum thus represents a purely interfacial defect: it is confined to the tangential top surface and absorbs the topological charge that the degenerate planar anchoring at the water interface must accommodate given rectangular boundary imposed by the tilted wall anchoring, without requiring any singular distortion of the director field in the bulk.

Under homeotropic anchoring at the air interface, by contrast, defects were never observed as isolated point singularities but instead took the form of disclination lines running along the microwell edges. We identified two distinct line configurations. The first is a single disclination line that crosses transversely between the two long edges of the microwell (Fig.~\ref{fig:fig2}e--h).
In this configuration, shown in Fig.~\ref{fig:fig2}g,h, the disclination line allows the anchoring conditions to be simultaneously satisfied at the upper interface and at the bottom wall: on the left side of the well the director acquires an orientation lying in the $xy$-plane, and this in-plane reorientation allows the director field on either side to relax smoothly toward the homeotropic condition at the top interface while remaining compatible with the tilted anchoring at the walls. This asymmetry in the director field also explains the asymmetric appearance of both the experimental and simulated POM images in Fig.~\ref{fig:fig2}f: under crossed polarizers at $0\degree$, a dark region appears on the right side of the well, where the director remains close to normal to the interface throughout the depth of the well, while the left side, hosting the in-plane reorientation, appears bright and birefringent.

The second kind of defective configuration observed under normal anchoring instead consists of two disclination lines running parallel to, and pinned along, the long edges of the microwell (Fig.~\ref{fig:fig2}i--l). Here, rather than crossing the well, each line remains localized against a single wall over its entire length, as seen in the $xy$- and $xz$-plane director fields of Fig.~\ref{fig:fig2}k,l; the two lines bound a central region in which the director recovers the homeotropic orientation, flanked by two narrow wall-locked regions accommodating the mismatch between the $23.6\degree$ tilted wall anchoring and the vertical top anchoring.

\begin{figure*}[t!]
\centering
\includegraphics[width=.98\linewidth]{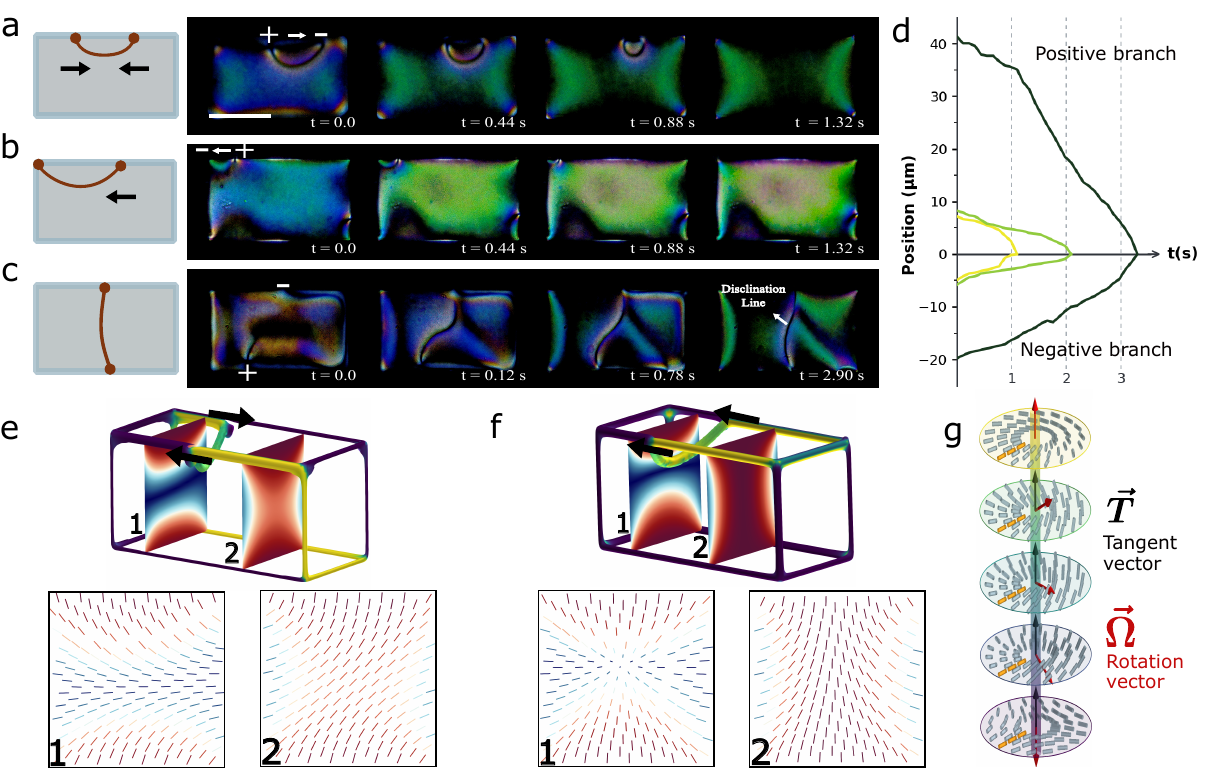}
\caption{\textbf{Defect dynamics.} (a) Demonstration of defect annihilation along a long edge in experiments. The positive edge of the defect moves faster than the negative edge. (b) Defect annihilation with one terminal point of the disclination pinned at the vertex of the microwell. (c) Stabilization of a disclination occurs when its terminal points are located on opposite edges of the microwell. (d) Distance between the positive and negative edge of annihilating disclination lines as a function of time. (e-f) Defect dynamics in simulations. Disclination lines mark the separation point between segments on the microwell edges featuring a $+1/2$ profile (yellow) from regions featuring a $-1/2$ profile (purple). The yellow positive-like regions move along the purple negative-like edges, resulting in the motion of the disclination line. If the two edges move in different directions (panel~e), the line becomes trapped and cannot move, thereby stabilizing. If both edges move in the same direction (panel~f), the defect line tends to escape toward the boundaries, resulting in an unstable defect line that eventually reduces to a positive-like loop on the upper face of the microwell. (g) Cartoon of the continuous three-dimensional deformation of the director field along a disclination line from a $+1/2$ to $-1/2$ defect profiles. The colouring represents $\cos \beta=\bm{T} \cdot \bm{\Omega}$, where $\bm{T}$ (black arrow) and $\bm{\Omega}$ (red arrow) are the local tangent to the disclination line and rotation vector, respectively~\cite{schimming2022singularity,schimming2023kinematics,head2024majorana,negro2025topology}.}
\label{fig:fig3}
\end{figure*}

\paragraph*{Disclination line dynamics and stabilization.}
The disclination lines described above are not simply prescribed by the interfacial boundary conditions but emerge as the outcome of a dynamical relaxation process. To understand which line configurations survive as long-lived states and which instead relax away into the prescribed baseline configurations, we tracked the time evolution of disclination lines following a quench of the LC into the homeotropic (air) state (Fig.~\ref{fig:fig3}).

In all cases, disclination lines terminate at the microwell edges, where they pinch into the boundary. Each terminal point carries a well-defined sign, positive or negative, inherited from the $\pm 1/2$ character of the line~\cite{schimming2022singularity}, and the dynamics of a given line is controlled almost entirely by the relative position and sign of its two terminal points. When both terminal points lie on the same long edge of the microwell (Fig.~\ref{fig:fig3}a), or when one terminal point is pinned at a vertex while the other remains free to move along an edge (Fig.~\ref{fig:fig3}b), the line is unstable and undergoes annihilation: the two terminal points approach each other and merge, erasing the disclination. In both cases the positive terminal point consistently moves faster than the negative one during the approach, in agreement with previous experimental and theoretical studies of interacting half-integer disclinations~\cite{blanc2005dynamics,krommydas2023hydrodynamic,vromans2016orientational,missaoui2020annihilation,pawale2023dynamic}. This asymmetry in mobility is quantified in Fig.~\ref{fig:fig3}d, where the positive-negative terminal point separation decays asymmetrically in time, with the positive point covering the larger portion of the separating distance before annihilation.

A qualitatively different outcome is observed when the two terminal points of a disclination line lie on opposite long edges of the microwell (Fig.~\ref{fig:fig3}c). In this geometry, rather than annihilating, the line is stabilized and persists as a long-lived, essentially static state, with its terminal points remaining pinned at fixed positions on the two opposing edges over the full duration of our observations.

To rationalize why some terminal-point configurations lead to annihilation while others are stabilized, we turned to our LB simulations, which allow us to resolve the full director field along the microwell edges. We find that the terminal points of a disclination line coincide with points where the director configuration along the boundary changes character discontinuously. Along each long edge, away from any terminal point, the director settles locally into one of two distinct arrangements compatible with the tilted wall anchoring: a splayed configuration or a bent configuration. [An example of these two different arrangements can be appreciated in the top left (splay) and top right (bend) corners in Fig.~\ref{fig:fig3}e1.] We label these two arrangements by color in Fig.~\ref{fig:fig3}e-f, with purple denoting splay-like regions and yellow denoting bend-like regions (Fig.~\ref{fig:fig3}g); a terminal point of a disclination line always sits exactly at the discontinuous purple-to-yellow crossover along the edge, consistent with the singular character of a disclination as the point separating two topologically distinct director arrangements.

This analysis reveals the mechanism controlling stability. Because each positive terminal point is flanked by a splay region on one side and a bend region on the other, the resulting dynamics pushes the boundary crossover points along the edge in a direction that depends on the relative arrangement of splay/bend regions on the two opposing edges of the microwell. When the two opposing edges carry \emph{alternating} boundary configurations, i.e., a splay (purple) segment on one edge facing a bend (yellow) segment on the other, as in Fig.~\ref{fig:fig3}e, the positive terminal points on the two edges are driven in opposite directions along the well. The drift of the terminal points in opposite directions is what stabilizes the disclination line: the line cannot shrink or slide toward either end of the well without moving its terminal points against this effective force, and it instead settles into the long-lived configuration seen in Fig.~\ref{fig:fig3}c.

If, instead, the two opposing edges carry the \emph{same} boundary configuration, i.e., purple faces purple or yellow faces yellow, as in Fig.~\ref{fig:fig3}f, the positive terminal points on the two edges are driven in the same direction. The disclination line is then no longer pinned against a restoring effective force and instead propagates along the long direction of the well, sweeping through the microwell until it reaches and adheres to the edges bounding the upper face. This propagation ultimately eliminates the line altogether, leaving a defect-free configuration in which the director is oriented close to vertical throughout the bulk of the well, except in narrow regions near the side walls -- the same homeotropic baseline configuration discussed for Fig.~\ref{fig:fig1}j.

The splay/bend character of the two opposing edges therefore determines the fate of a disclination line: alternating segments trap it, while matching segments let it escape. A stabilized line separates a region where the director stands perpendicular to the upper face from one where it lies flat against it -- the same structure seen in the director fields and POM textures of Fig.~\ref{fig:fig2}e-h.

\section{Discussion}
Taken together, our observations establish that the fluidic medium contacting the open face of a microwell selects both the dimensionality and stability of topological defects in confined nematic LCs. At an aqueous interface enforcing degenerate tangential anchoring, the system relieves boundary frustration through a single surface point defect---a $+1$ boojum---that absorbs topological charge at the fluidic surface while leaving the bulk liquid crystal defect-free. At an air interface enforcing homeotropic anchoring, the mismatch between vertical alignment and the $23.6\degree$ wall tilt cannot be resolved smoothly, generating half-integer disclination lines pinned along the cavity edges. The fate of these disclinations is governed by a geometric edge-decoration rule: line endpoints sit at boundaries separating splay-like and bend-like director regions along the edges. When opposing long edges feature alternating splay and bend segments, their endpoints are driven in opposite directions, trapping the disclination in a stable state. When opposing segments match, the endpoints move in concert, allowing the line to sweep across the well and escape through the top interface.

Beyond clarifying these fundamental defect dynamics, these findings establish key design principles for reconfigurable soft-matter systems and micro-optical devices. Both components are experimentally tunable: the wall easy axis can be tailored chemically during fabrication, while interfacial anchoring at the open face can be retuned in situ through the adsorption of surfactants, lipids, or biological analytes~\cite{brake2003biomolecular,kim2018self,carlton2013chemical,dedeoglu2026soft}. This combined control presents a practical, scalable route to write, stabilize, or erase specific defect states across microwell arrays on demand. In micro-optics and photonics, such arrays can function as switchable micro-lenses, dynamic polarization gratings, or reconfigurable optical phase masks~\cite{humar2010microlasers,sasaki2016large}. Furthermore, because subtle changes in surface-active species alter interfacial anchoring and drive disclination transitions, these microwells serve as sensitive microfluidic biosensing platforms capable of transducing molecular binding events directly into distinct, macroscopic optical patterns~\cite{miller2013introduction,carlton2013chemical,dedeoglu2026soft,esmaeilzadeh2026nanoparticle}.

More broadly, understanding how edge geometry, surface tilt, and fluidic interfaces couple to shape topological defects offers valuable insights for soft matter physics and microfluidics. Bounding nematics within sharp-edged micro-cavities featuring deformable or mobile boundaries creates a versatile testbed for studying topological symmetry breaking, defect transport, and elastohydrodynamic interactions~\cite{chuang1991cosmology,duclos2020topological,smalyukh2020review}. These principles can be further extended to direct the assembly of micro-particles, guide active biological materials, or design smart meta-surfaces where external chemical or mechanical inputs trigger deterministic structural transformations~\cite{musevic2006two,luo2018tunable,turiv2020topology,wang2016topological}.

\section*{Materials and Methods}
\label{sec:methods}

\subsection{Materials}
4-Cyano-4$'$-pentylbiphenyl (5CB) and 4-(3-acryloyoxy-propyloxy) benzoic acid 2-methyl-1,4-phenylene ester (RM257) were purchased from HCCH Jiangsu Hecheng Chemical Materials Co., Ltd. (China) Dimethyloctadecyl[3-(trimethoxysilyl)-propyl]ammonium chloride (DMOAP), photoinitiator (1-hydroxycy-clohexyl phenyl ketone), anhydrous acetone and toluene were obtained from Sigma-Aldrich (St. Louis, USA). Anhydrous ethanol was purchased from Isolab (Eschau, Germany). Poly(dimethylsiloxane) (PDMS) and trichloro(octyl)silane (OTS) were purchased from Sigma-Aldrich (St. Louis, USA). Methyl orange (MO) was purchased from Merck (Damstadt, Germany). Epoxy was purchased from Epotek-Epoxy Technology (Augsburg, Germany) Purification of water (18.2 M$\Omega$ cm resistivity at 25\,\textdegree C) was performed using Heal Force Smart Mini water purification system (Shanghai, China).

\subsection{Preparation of 5CB filled microwells and optical characterization}
For the preparation of PDMS solution, the prepolymer was mixed with elastomer curing agent in 10:1 weight ratio. Then, the solution was poured onto OTS-coated silicon wafer molds containing micron-sized protrusions and cured overnight at 80\,\textdegree C. The surfaces of the PDMS microwells were coated with OTS using the chemical vapor deposition method. To prepare replicas of the microwells, PDMS solution was poured onto OTS-coated PDMS microwells containing protrusions. After curing, PDMS molds containing micropillars were obtained. A commercial electronic-grade epoxy was deposited onto a glass slide and the PDMS mold was placed on an epoxy drop in a manner that prevented bubble formation. Then, the assembly was left at room temperature for 2 days to allow complete curing. At the end, The PDMS molds were peeled away from the epoxy surface and epoxy microwells were obtained. The microwells were then immersed in the aqueous solution of 2\% by volume of DMOAP in water for 1 hour and then rinsed with ethanol and water, and dried using a nitrogen stream. Finally, the microwells were filled with 5CB using a spin coater at 1000 rpm for 5 minutes. Epoxy microwells filled with 5CB were placed into a cuvette filled with pure water for planar anchoring at the top surface. Images of the microwells were acquired by using an Olympus BX53M microscope equipped with linear polarizer and analyzer (Olympus Inc., Japan).

\subsection{Calculation of tilt angle of 5CB on DMOAP functionalized epoxy surface}
Sandwich cells were assembled using DMOAP-coated glass substrates, providing homeotropic anchoring, and flat epoxy surfaces. Conoscopic images were acquired using a polarized optical microscope equipped with crossed polarizers and a Bertrand lens. Deviations from ideal homeotropic alignment were quantified by measuring the displacement of the conoscopic interference cross from the center of the field of view, which corresponds to the reference position for perfectly homeotropic alignment.

\subsection{Hydrodynamic equations of motion}
We define the physics of nematic LCs by considering the fluid velocity $\bm{v}(\bm{r},t)$, and the tensor order parameter $\bm{Q}(\bm{r},t)$~\cite{degennes1993physics,kleman2003soft}, whose principal eigenvector is the director field $\bm{n}$, which captures the orientational organization of rod-shaped LC molecules.

The system is characterized by a free energy functional $\mathcal{F}=\int f  \, \rm{dV} $ defined in terms of the free energy density $f = f^{\rm LC} + f^{\rm anch}$, where the first term describes the isotropic--nematic transition:
\begin{equation}
\begin{split}
    f^{\rm LC} &=  \frac{A_0}{2}
    \left(1-\frac{\chi}{3}\right)
    \operatorname{Tr}\bm{Q}^2
    -\frac{A_0\chi}{3}
    \operatorname{Tr}\bm{Q}^3\\
    &+\frac{A_0\chi}{4}
    (\operatorname{Tr}\bm{Q}^2)^2
    +\frac{L}{2}(\nabla\bm{Q})^2.
\end{split}
\label{eq:bulk-elas}
\end{equation}
Here, $A_0$ is a positive constant setting the energy-scale of nematic alignment, while $\chi$ is a temperature-like parameter that controls the isotropic--nematic transition. The isotropic phase is favored for $\chi<\chi_{\mathrm{cr}}=2.7$, whereas the nematic phase is favored above this threshold.  The last term in Eq.~\eqref{eq:bulk-elas} represents the elastic free-energy density associated with LC deformations in the single-elastic constant approximation~\cite{degennes1993physics}.
Together, the bulk energy coefficient $A_0$ and the elastic constant $L$ define the characteristic coherence length, given by $\xi_{\rm c}=\sqrt{A_0/L}$.

The second term in the energy density function is the anchoring contributions to the free energy
\begin{equation}
f^{\rm anch}
=
\frac{1}{2}W \left[
\nabla\phi \cdot \bm{Q} \cdot \nabla\phi - \left(S\cos^2\theta_0-\frac{S}{3} \right)
\vert \nabla\phi \vert^2
\right]^2,
\label{eq:anch}
\end{equation}
defining the preferred LC orientation at the epoxy-LC interface and the top surface of the microwells~\cite{fournier2005modeling}.
Here $\phi$ is an auxiliary field decaying at a distance $\zeta$ from any wall as $\phi=\tanh(\zeta/\xi_{\rm w})$, with $\xi_{\rm w}$ being the penetration length of the LC. Anchoring strength is given by $W$ and preferred angle $\theta_0$ is measured from the vertical axis and is set to $24^\circ$ at the epoxy--LC
interface. At the top surface, homeotropic and tangential anchoring
correspond to $\theta_0=0^\circ, 90^\circ$, respectively.

The $\bm{Q}$ tensor evolves in time according to the Beris--Edwards equation~\cite{beris1994thermodynamics}
\begin{equation}
D\bm{Q} = \bm{S}(\bm{W,Q}) + \gamma^{-1}\bm{H},
\label{eq:Berisedwards}
\end{equation}
where $D = \partial_t+\bm{v}\cdot\nabla$ is the material derivative. The first term on the right-hand side of Eq.~\eqref{eq:Berisedwards} captures how velocity gradients rotate and stretch the LC~\cite{beris1994thermodynamics,denniston2004lattice}
\begin{equation}
\begin{split}
\bm{S}(\bm{W},\bm{Q})
&=(\lambda \bm{D}+\bm{\omega})
\cdot
\left(\bm{Q}+\frac{\bm{I}}{3}\right)\\
&+ \left(\bm{Q}+\frac{\bm{I}}{3}\right)
\cdot
(\lambda \bm{D}-\bm{\omega})\\
&-2\lambda
\left(\bm{Q}+\frac{\bm{I}}{3}\right)
\operatorname{Tr}(\bm{Q}\cdot\bm{W}).
\end{split}
\label{eq:rotation}
\end{equation}
Here $\bm{I}$ is the identity matrix and $\bm{W} = \nabla v$ is the velocity gradient tensor, while $\bm{D} = (\bm{W}+\bm{W^T})/2$ and $\bm{\omega} =(\bm{W}-\bm{W^T})/2$ are its symmetric and anti-symmetric parts, respectively. Furthermore, $\lambda$ is the flow-alignment parameter.
In the last term of Eq.~\eqref{eq:Berisedwards}, $\gamma^{-1}$ is rotational diffusion constant and $\bm{H}$ is molecular field that is given by
\begin{equation}
\bm{H}
=
-\frac{\delta \mathcal{F}}{\delta \bm{Q}}
+
\frac{\bm{I}}{3}
\operatorname{Tr}
\left(
\frac{\delta \mathcal{F}}{\delta \bm{Q}}
\right).
\label{eq:molecularfield}
\end{equation}

The fluid velocity $\bm{v}$ evolves according to the incompressible ($\nabla\cdot\bm{v} = 0$) Navier--Stokes equation,
\begin{equation}
\rho \frac{D\bm{v}}{Dt}
= -\nabla p
+ \nabla \cdot \left( \bm{\sigma}^{\mathrm{visc}}
+
\bm{\sigma}^{\mathrm{LC}}
\right)
\label{eq:navier-stokes}
\end{equation}
where $\rho$ is the fluid density and $p_{\rm h}$ is the hydrodynamic pressure. The stress tensor is broken into two contributions. The viscous part  $\bm{\sigma}^{visc} = \eta \bm{D}$,
where $\eta^{\rm{visc}}$ is the shear viscosity of the fluid.
The elastic stress arising from LC deformations is given by
\begin{equation}
\begin{split}
\bm{\sigma}^{\mathrm{LC}}
&= -\lambda\,\bm{H}\cdot
\left(\bm{Q}+\frac{\bm{I}}{3}\right)
-\lambda\left(\bm{Q}+\frac{\bm{I}}{3}\right)\cdot\bm{H}
\\&+2\lambda
\left(\bm{Q}+\frac{\bm{I}}{3}\right)
\operatorname{Tr}(\bm{Q}\cdot\bm{H})
+\bm{Q}\cdot\bm{H}
-\bm{H}\cdot\bm{Q}
\\&-\nabla\bm{Q}
:
\frac{\partial f}{\partial(\nabla\bm{Q})}.
\end{split}
\label{eq:Lc-stress-tensor}
\end{equation}

Eqs.~\eqref{eq:Berisedwards} and~\eqref{eq:navier-stokes} are solved through a 3D hybrid Lattice-Boltzmann approach~\cite{denniston2001lattice,denniston2004lattice,carenza2019lattice}, which solves Eq.~\eqref{eq:Berisedwards} via a finite difference scheme while and Eq.~\eqref{eq:navier-stokes} by a standard LB approach. A complete list of parameters values is provided in Table~\ref{tab:sim_params}.

\begin{table}[htbp]
\caption{Simulation parameters used in the 3D hybrid Lattice Boltzmann--Beris--Edwards model (reported in lattice units).}
\label{tab:sim_params}
\begin{ruledtabular}
\begin{tabular}{llc}
\textbf{Category / Parameter} & \textbf{Symbol} & \textbf{Value} \\
\hline
\multicolumn{3}{l}{\textit{Grid \& Integration}} \\
Physical domain size & $L_x \times L_y \times L_z$ & $ 64 \times 128 \times 64$ \\
Time step & $\Delta t$ & $1.0$ \\
\hline
\multicolumn{3}{l}{\textit{Lattice Boltzmann Hydrodynamics}} \\
Fluid density & $\rho$ & $2.0$ \\
Viscosity & $\eta$ & $5/3$ \\
\hline
\multicolumn{3}{l}{\textit{Landau--de Gennes Free Energy \& Dynamics}} \\
Bulk energy scale & $A_0$ & $0.13$ \\
Effective temperature & $\chi$ & $2.95$ \\
Elastic constants & $L$ & $0.03$ \\
Flow-alignment parameter & $\lambda$ & $0.7$ \\
Rotational diffusion & $\gamma^{-1}$ & $1.00$ \\
\hline
\multicolumn{3}{l}{\textit{Interfacial Anchoring}} \\
Anchoring strength & $W$ & $0.05$ \\
Epoxy wall easy axis & $\theta_0$ & $24^\circ$ \\
Top boundary easy axis & $\theta_{\text{top}}$ & $0^\circ$ / $90^\circ$ \\
\end{tabular}
\end{ruledtabular}
\end{table}

\subsection{Defect lines}

To identify and characterize disclination lines in the nematic configuration, we use the disclination-line tensor~\cite{schimming2022singularity,schimming2023kinematics,schimming2024tensor}, constructed from spatial derivatives of the $\bm{Q}$ tensor,
\begin{equation}
D_{\alpha\beta}
=
\epsilon_{\alpha\mu\nu}
\epsilon_{\beta\ell k}
(\partial_{\ell}Q_{\mu\lambda})
(\partial_{k}Q_{\nu\lambda}).
\label{eq:disclination-tensor}
\end{equation}
This representation is useful because the disclination-line tensor can be
interpreted as the dyadic product of the rotation vector $\bm{\Omega}$ and the
local line tangent $\bm{T}$ (see Fig.~\ref{fig:fig3}g), scaled by the scalar field $s(\bm{r})$:
\begin{equation}
\bm{D}
=
s(\bm{r})\,\bm{\Omega}\otimes\bm{T}.
\label{eq:disclination-tensor-dyad}
\end{equation}
The scalar field $s(\bm{r})$ can be interpreted as the inverse of the scalar order parameter of the $\bm{Q}$ tensor. Its value reaches a maximum at the disclination-line core. We identified defects as iso-surfaces satisfying $s(\bm{r})=s_{\mathrm{iso}}$. For the boojum defect, $s_{\mathrm{iso}}=0.03$ (Fig.~\ref{fig:fig2}c,d); for the single defect line, $s_{\mathrm{iso}}=0.1$ (Fig.~\ref{fig:fig2}g,h); and for the two disclination
lines along the microwell walls, $s_{\mathrm{iso}}=0.024$
(Fig.~\ref{fig:fig2}k,l). Further analysis of this scalar parameter also allowed us to visualize the winding effects caused by the boundary conditions. For Fig.~\ref{fig:fig3}e,f, $s_{\mathrm{iso}}=0.024$ was selected as the iso-surface value.
Additionally, the tensor provides a local description of the defect structure and distinguishes between triradius-like, comet-like, and twist-like disclinations~\cite{head2024majorana,negro2025topology} (Fig.~\ref{fig:fig3}g) using the inner product
\begin{equation}
\cos(\theta) = \bm{T}\cdot\bm{\Omega}.
\label{eq:disclination-charge}
\end{equation}
A value of $+1$ corresponds to comet-like behavior, a value of $-1$ corresponds to triradius-like behavior, and a value of $0$ corresponds to twist-like defect behavior.

\subsection{Simulated POM images}

POM images are generated following the procedure of Chen \emph{et al.}~\cite{chen2024lcpom} using the accompanying Python package LCPOM.
From the simulated $\bm{Q}$ tensor, the local director $\bm{n}$ and scalar
order parameter $S$ are extracted. Because a nematic liquid crystal is
optically anisotropic, the extraordinary component of light experiences a
refractive index that depends on the orientation of the local director
relative to the light-propagation direction. The local effective
extraordinary refractive index is therefore calculated as
\begin{equation}
n_e(\beta)
=
\frac{n_o(S)n_e(S)}
{\sqrt{
n_o^2(S)\sin^2\beta+n_e^2(S)\cos^2\beta
}},
\label{eq:effective-extraordinary-index}
\end{equation}
where $\beta$ is the angle between the local director and the
light-propagation direction, and $n_o(S)$ and $n_e(S)$ are the principal
ordinary and extraordinary refractive indices, respectively, which depend on
the local scalar order parameter. In regions where the scalar order parameter
is low, such as disclination cores~\cite{wang2016experimental}, the reduced optical anisotropy can result
in dark regions in the calculated image.
Light is assumed to propagate along the $z$ direction, and the sample is
divided into layers of thickness $\mathrm{d}z$. Within each layer, the ordinary
and extraordinary components of the electric field accumulate the optical
phases
\begin{equation}
\phi_o
=
\frac{2\pi n_o}{\lambda_{\rm{l}}}\,\mathrm{d}z,
\qquad
\phi_e
=
\frac{2\pi n_e(\beta)}{\lambda_{\rm{l}}}\,\mathrm{d}z,
\label{eq:optical-phases}
\end{equation}
where $\lambda_{\rm{l}}$ is the wavelength of light. The Jones matrix of an individual
layer in its local optical frame is then given by
\begin{equation}
\bm{D}_{\rm J}
=
\begin{pmatrix}
e^{i\phi_e} & 0 \\
0 & e^{i\phi_o}
\end{pmatrix}.
\end{equation}
To express the optical response in the laboratory frame, this matrix is
rotated according to
\begin{equation}
\bm{S}_r
=
\bm{R}^{T}(\alpha)\,
\bm{D}_{\rm J}\,
\bm{R}(\alpha),
\label{eq:rotated-jones-matrix}
\end{equation}
where $\alpha$ is the in-plane angle of the local director relative to the
polarizer axis, and
\begin{equation}
\bm{R}(\alpha)
=
\begin{pmatrix}
\cos\alpha & -\sin\alpha \\
\sin\alpha & \cos\alpha
\end{pmatrix}.
\end{equation}
Depending on $\alpha$ and the accumulated phases $\phi_e$ and $\phi_o$,
certain regions may appear dark because of the local director orientation (Fig.~\ref{fig:fig1}h).
For each image pixel $(x,y)$, the optical response is accumulated by
multiplying the Jones matrices of all layers along the propagation direction,
\begin{equation}
\bm{P}(x,y)
=
\bm{S}_r^{(N_z)}
\bm{S}_r^{(N_z-1)}
\cdots
\bm{S}_r^{(2)}
\bm{S}_r^{(1)}.
\label{eq:accumulated-jones-matrix}
\end{equation}
Because the director orientation, tilt angle, and scalar order parameter may
vary between layers, the calculated POM image represents the accumulated
optical response of the entire liquid-crystal column rather than the director
configuration within a single plane. Consequently, defect structures
localized within a narrow range of $z$ may be partially obscured by the
optical contribution of the surrounding bulk nematic
(Fig.~\ref{fig:fig2}f).

\begin{acknowledgments}
L.N.C. and T.A. acknowledge the support of the TÜBİTAK 2232/B program (project no. 123C289). L.N.C. thanks Dr. Giuseppe Negro for useful discussions.

\emph{Author contributions}---E.B. and L.N.C. conceived and supervised the research. A.K. performed the experiments and analyzed the experimental data.  T.A. performed the simulations and analyzed the simulated data. E.B. and L.N.C. wrote the manuscript. A.K. and T.A. prepared the figures.
The authors declare no competing interests.
\end{acknowledgments}

\bibliography{microwells}

\end{document}